\documentclass[article]{aa}

\usepackage{graphicx}
\usepackage{txfonts}
\usepackage{amsmath}
\usepackage{booktabs}
\usepackage[flushleft]{threeparttable}
\usepackage[colorlinks=true,linkcolor=blue,allcolors=blue]{hyperref}

\newcommand{\Mdot}{\dot{M}} \newcommand{\Msun}{M_{\odot}} \newcommand{\lEdd}{\lambda_{\rm Edd}} \newcommand{\Rbhl}{R_{\rm BHL}}


\defcitealias{vonFellenberg2026_darkcluster}{vFLR26}
\defcitealias{Lalakos2025}{L25}

\begin{document}

\title{Ghosts of the Minispiral: modeling the hidden isolated black holes in the Galactic Center with MHD simulations}
\titlerunning{Ghosts of the Minispiral}
\authorrunning{Labaj et al.}

\author{ Mat\'{u}\v{s} Labaj\inst{1} \and Sebastiano D. von Fellenberg\inst{2,3} \and Sean M. Ressler\inst{2,4} \and Bart Ripperda\inst{2,5,6,7} \and
  Michal Zaja\v{c}ek\inst{1} \and Aretaios Lalakos\inst{2} }

\institute{ Department of Theoretical Physics and Astrophysics, Masaryk University, Kotl\'a\v{r}sk\'a 2, 611\,37 Brno, Czech Republic\\
  \email{labaj@physics.muni.cz} \and Canadian Institute for Theoretical Astrophysics, University of Toronto, 60 St.~George St, Toronto, ON M5S 3H8,
  Canada \and Max-Planck-Institut f\"ur Radioastronomie, Auf dem H\"ugel 69, 53121 Bonn, Germany \and Department of Physics $\&$ Astronomy, University of Tennessee, Knoxville, 1408 Circle Dr 401, Knoxville, TN 37996, USA \and Department of Physics, University of Toronto, 60
  St.~George St, Toronto, ON M5S 1A7, Canada \and David A.~Dunlap Department of Astronomy \& Astrophysics, University of Toronto, Toronto, ON M5S 3H4,
  Canada \and Perimeter Institute for Theoretical Physics, 31 Caroline St.~North, Waterloo, ON N2L 2Y5, Canada }

\date{Received \today\ ; accepted \ldots}

\abstract
  {The Milky Way's nuclear star cluster probably hosts $\sim 10^{4}$ stellar-mass black holes (SBHs). MICADO, the first-light imager of the Extremely Large Telescope, could detect them in the near-infrared if they accrete enough gas, most likely while crossing the minispiral, dense ionized streamers in the central parsec. A companion study estimated their Bondi--Hoyle--Lyttleton accretion rate with outflow losses calibrated on hot, adiabatic flows. In the minispiral, however, cooling is expected to be efficient.}
  {We model their accretion including radiative cooling and a dynamically important magnetic field, and predict whether MICADO can detect them.}
  {We run 3D ideal magnetohydrodynamic (MHD) simulations of $10\,\Msun$ SBHs in a radiatively efficient $10^{4}\,$K wind, down to an effective inner boundary at $\sim 10^{6}$ gravitational radii.}
  {The captured gas is magnetically dominated and forms dense, cold, low-angular-momentum filaments. Rapid cooling suppresses outflow, so almost all of it falls through our inner boundary. When the upstream field is perpendicular to the SBH velocity, cooled gas collects into the midplane. When it is parallel, the field resists compression of the gas behind the SBH, and the accretion rate is four times lower. Varying the sink radius $r_{\rm in}$ gives $\Mdot \propto r_{\rm in}^{s}$ with $s \approx 0.10$--$0.24$, much shallower than $s \approx 1/2$ in radiatively inefficient flows. Assuming a hot, magnetically arrested flow with the steeper $s$ of general-relativistic MHD simulations inside the circularization radius, this hybrid extrapolation gives horizon Eddington ratios $\lEdd \approx 2$--$6\times 10^{-7}$, above the estimated MICADO threshold of $\sim 10^{-7}$.}
  {Despite the uncertainties of modeling the flow and radiation within our inner boundary, we further support the prediction that a relatively large population of SBHs should be detectable in the Galactic Center with MICADO, as long as enough co-orbit with the minispiral. Future work modeling the entire dynamical range of accretion, including its transition to radiative inefficiency, will be able to fully confirm this expectation.}


\maketitle

\section{Introduction}
\label{sec:intro}

The central parsec of the Galaxy harbors the densest stellar environment in the Milky Way \citep{Genzel2010,Ciurlo2025}. Its nuclear star cluster is thought to have formed roughly 80\,\% of its mass more than $10\,$Gyr ago, about $15\,\%$ some $3\,$Gyr ago, and a few percent in the last few $100\,$Myr \citep{Pfuhl2011,Schoedel2020}.  
A competing hypothesis argues that the bulk ($\sim 93\,\%$) of the stars formed $\sim 5\,$Gyr ago \citep{Chen2023}. 
Regardless, the most recent episode, $\sim 4$--$6\,$Myr ago, had a top-heavy initial mass function \citep{Paumard2006,Bartko2010,Lu2013,vonFellenberg2022}. Fokker--Planck and $N$-body models predict that there should be $\sim 10^{4}$ stellar-mass black holes (SBHs) within the central parsec at the present day \citep{Bahcall1976,Generozov2018,Zhang2024}, consistent with astrometric limits on an extended mass \citep{GravityCollaboration2024_extendedMass}. This so-called \emph{dark cluster} of non-luminous remnants has so far been constrained only through its gravitational influence on stellar orbits \citep{Morris1993,Miralda2000}. Measuring it would test mass segregation in galactic nuclei \citep{Alexander2017}. It would also calibrate the rates of extreme-mass-ratio inspirals, in which an SBH spirals into a supermassive black hole, for the Laser Interferometer Space Antenna \citep[LISA;][]{AmaroSeoane2023}. At present, however, no isolated member of this cluster has been firmly identified. The X-ray point sources of the central parsec, whose nature is debated \citep{Hailey2018,Zhu2018}, could represent the brightest tail of the binary population. So could the black-hole candidate transient MAXI~J1744$-$294, which Faraday rotation places within the nuclear star cluster \citep{Parra2026,Michail2026}. Isolated SBHs remain below the sensitivity of 8-m-class facilities \citep{AgolKamionkowski2002}.

\begin{figure*}[t]
\centering
\includegraphics[width=\columnwidth]{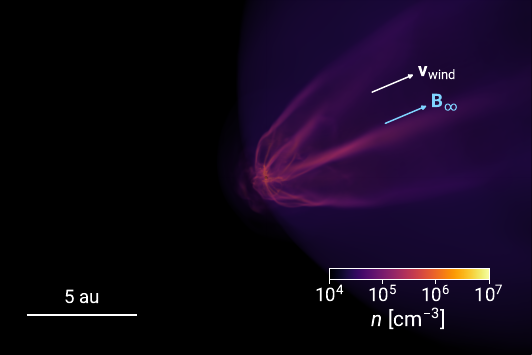}\hfill
\includegraphics[width=\columnwidth]{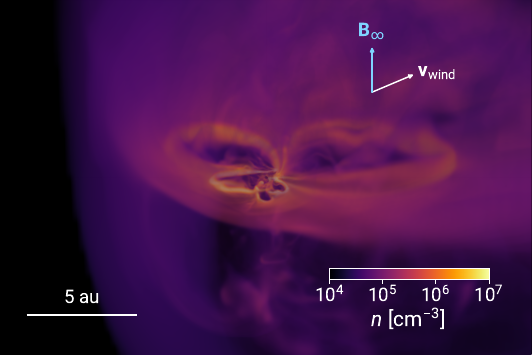}
\caption{Volume rendering of the number density in F$_{10,\parallel}$ (left) and F$_{10,\perp}$ (right; Sect.~\ref{sec:setup}) at $t = 150\,$yr, seen from the same direction and with the same opacity and color scale, opacity increasing monotonically with density. The wind blows along $\hat{x}$ and the
upstream magnetic field lies along $\hat{x}$ (left) and $\hat{z}$ (right) (arrows); the SBH is at the center of each panel.}
\label{fig:3d}
\end{figure*}
The first-light imager of the Extremely Large Telescope (ELT), the Multi-AO Imaging Camera for Deep Observations (MICADO; \citealt{Davies2021,Sturm2024}), will image the central parsec at the angular resolution of a 39-m telescope.
In a companion study \citep[hereafter \citetalias{vonFellenberg2026_darkcluster}]{vonFellenberg2026_darkcluster} we estimate that MICADO can detect SBHs that accrete from the minispiral if their Eddington ratio at the horizon is $\lEdd \gtrsim 10^{-7}$. 
Here $\lEdd \equiv \Mdot/\Mdot_{\rm Edd}$, where $\Mdot$ is the mass accretion rate, $\Mdot_{\rm Edd} \equiv L_{\rm Edd}/(\eta c^{2})$ is the Eddington accretion rate, and $\eta = 0.1$ is the radiative efficiency. 
The most likely source of accretion for these black holes is the minispiral (Sgr~A West), which is a set of ionized gas streamers \citep{Zhao2009} that orbit within the central parsec of the supermassive black hole, Sagittarius A* (Sgr~A*). Its electron density is $n_{e}\sim 3$--$21\times 10^{4}\,\mathrm{cm}^{-3}$ and its kinetic temperature is $T\sim 5000$--$13\,000\,$K \citep{Zhao2010}. 
For a detection limit of $\lEdd\gtrsim 10^{-7}$, $\mathcal{O}(10^{2})$ isolated SBHs may become observable, namely those co-orbiting with the minispiral.  An SBH of mass $M_{\bullet}$ moving at velocity $v_{\infty}$ relative to gas of density $\rho_{\infty}$ and sound speed $c_{\rm s,\infty}$ captures that gas at the Bondi--Hoyle--Lyttleton (BHL) accretion rate $\Mdot_{\rm BHL} \propto G^{2}M_{\bullet}^{2}\rho_{\infty}\,(v_{\infty}^{2}+c_{\rm s,\infty}^{2})^{-3/2}$ \citep{HoyleLyttleton1939,BondiHoyle1944,Bondi1952}, where $G$ is the gravitational constant. 
Here and throughout, the subscript $\infty$ denotes the unperturbed gas far from the SBH.
An SBH on a randomly oriented orbit crosses the minispiral at roughly the local orbital speed of a few hundred $\mathrm{km\,s^{-1}}$, while an SBH that co-orbits with the minispiral moves relative to the gas at only tens of $\mathrm{km\,s^{-1}}$.
Because $\Mdot_{\rm BHL}$ falls as $v_{\infty}^{-3}$ once the motion is supersonic, i.e. once the sonic Mach number $\mathcal{M}_{\rm s} \equiv v_{\infty}/c_{\rm s,\infty}$ exceeds unity, a co-orbiting SBH is expected to accrete two to three orders of magnitude more than one on an inclined orbit \citep[see also][]{2015AcPol..55..203Z}. 

 The BHL accretion rate sets how much gas the SBH captures, at roughly the BHL radius $\Rbhl$, where its gravity overcomes the kinetic and thermal energy of the gas. Only part of this gas reaches the horizon: as it falls inward it is heated and drives outflows that carry gas back out, so that the inflow rate decreases with radius as $\Mdot_{\rm in} \propto r^{s}$. 
  The estimate in our companion study \citepalias{vonFellenberg2026_darkcluster} accounted for this reduction by calibrating to models appropriate for Sgr~A*-like accretion, where the flow is radiatively inefficient. 
  In this regime, analytic models allow $0<s<1$ \citep{BlandfordBegelman1999,Begelman2012}, while hydrodynamic and magnetohydrodynamic (MHD) simulations find $s\approx 0.4$--$0.75$, often close to $1/2$ in both Newtonian and relativistic gravity \citep{Pen2003,Pang2011,YuanWuBu2012,Sadowski2013,YuanNarayan2014,Ressler2018,Ressler2020a,Ressler2021,Xu2023,Lalakos2025}. 
  In \citetalias{vonFellenberg2026_darkcluster}, we specifically used $s \approx0.66$ as measured by \citet[hereafter \citetalias{Lalakos2025}]{Lalakos2025} in some of the longest-running general-relativistic MHD (GRMHD) simulations of the radiatively inefficient regime to date. 
  This relatively steep exponent is caused by strong outflows driven by a combination of magnetic forces, relativistic jet feedback, and accretion-driven winds in the magnetically arrested regime where the magnetic pressure near the horizon is comparable to the infalling ram pressure \citep{BisnovatyiKogan1974,Igumenshchev2003,Narayan2003,Tchekhovskoy2011}.

Gas accreting onto co-orbiting SBHs in the minispiral, however, is \emph{not} in this radiatively inefficient regime.
For example, if we take fiducial minispiral values of $10^{4}\,\mathrm{cm^{-3}}$ and $10^{4}\,$K, gas moving at $\sim 30\,\mathrm{km\,s^{-1}}$ is shock-heated to only $\sim 2 \times 10^{4}\,$K and compressed to $\sim 2 \times 10^{4}\,\mathrm{cm^{-3}}$. This gas cools $\sim 30$ times faster than it falls in from the BHL radius of a $10\,\Msun$ black hole (Appendix~\ref{app:upstream}).
Moreover, unlike in the analytical calculations and simulations discussed in the preceding paragraph, the minispiral gas is highly magnetized before it even interacts with the black hole.
Dust polarization gives mG magnetic fields in the arms \citep{Guerra2023,AkshayaHoang2024}, corresponding to an upstream plasma beta (the ratio of gas to magnetic pressure) $\beta_{\infty}$ of order unity or lower.
Such dynamically important magnetic fields can channel the inflow or hold it up against gravity \citep{IgumenshchevNarayan2002,Pang2011,Lee2014,Burleigh2017}.

In order to adapt our previous estimate for SBH detectability in the Galactic Center to the appropriate accretion regime, in this work we simulate radiatively efficient, highly magnetized accretion onto an SBH.
In particular, we place $10\,\Msun$ SBHs in a stream of gas with the density, temperature, and magnetization of the minispiral and apply optically thin cooling appropriate for this environment. 
Our simulations follow the gas from the BHL radius down to a radius $1.2\times10^{2}$
times smaller.
We measure how gas cooling and the orientation of the magnetic field relative to the wind velocity in the SBH rest frame change the accretion rate and how much of the captured gas continues inward. 
We then estimate what this implies for the Eddington ratio of such SBHs. 
Because our simulations have an effective inner boundary of $\sim 10^{6}\,r_{g}$, where $r_{g} = GM_\bullet/c^2$ is the gravitational radius, we estimate the accretion rates and Eddington ratios at the horizon by extrapolating inward with a piecewise power law that accounts for the expected transition from radiatively efficient to radiatively inefficient gas at the circularization radius.

To our knowledge, no published 3D MHD BHL simulation includes optically thin cooling at stellar-mass parameters. Existing BHL simulations are hydrodynamic \citep{Ruffert1994,Ruffert1996,Edgar2004,Antoni2019,Xu2023} or isothermal MHD \citep{Lee2014,Burleigh2017}, or adiabatic GRMHD \citep{Penner2011,Kaaz2023,Kim2025,Moscibrodzka2026}. Related adiabatic GRMHD simulations model Bondi accretion onto a black hole that does not move through the gas (\citealt{Cho2023,Galishnikova2025}; \citetalias{Lalakos2025}), and simulations of wind-fed accretion include cooling at supermassive or intermediate masses \citep{Ressler2018,Ressler2020,Solanki2023,Labaj2025}. 

This paper is organized as follows. In Sect.~\ref{sec:setup} we describe our computational methods, in Sect.~\ref{sec:results} we present our results, in Sect.~\ref{sec:disc} we discuss the implications of our results and extrapolate to the event horizon, and Sect.~\ref{sec:summary} concludes.

\section{Simulations of an SBH in the minispiral}
\label{sec:setup}

We model the SBH as a Newtonian point-source potential fixed at the origin, $\Phi = -GM_{\bullet}/r$, together with an absorbing sink
around it. 
We set $M_{\bullet} = 10\,\Msun$.
A uniform wind enters the box through the $-x$ face, where we impose the upstream
gas state as a boundary condition. The other five faces use outflow boundary conditions. 
The upstream magnetic field lies along $x$, parallel to the SBH velocity, or along $z$, perpendicular to it. The axes have no other meaning: the SBH does not rotate, and the uniform wind carries no net angular momentum. The upstream gas has temperature
$T_{\infty} = 10^{4}\,$K (corresponding to a sound speed of $c_{\rm s,\infty} = 15\,\mathrm{km\,s^{-1}}$), adiabatic index $\gamma = 5/3$, total particle density $n_{\infty} = 10^{4}\,\mathrm{cm}^{-3}$, plasma beta $\beta_{\infty} = 1$, and mean molecular weight $\mu = 0.62$. 
We set the speed of the SBH
relative to the gas to $v_{\infty} = 30\,\mathrm{km\,s^{-1}}$, which corresponds to a sonic Mach number of $\mathcal{M}_{\rm s} = 2$.
This choice is motivated by the application of SBHs co-orbiting with
the minispiral.
In this regime the SBH moves
supersonically, so a bow shock forms ahead of it, but slowly enough that the BHL radius and the BHL accretion rate stay large (i.e., the regime that MICADO is most likely to detect). 
The BHL radius is
\begin{equation}
  \Rbhl = \frac{2GM_{\bullet}}{v_{\infty}^{2}+c_{\rm s,\infty}^{2}} = 15.6\,\left(\frac{M_{\bullet}}{10\,\Msun}\right)\mathrm{au}
  \label{eq:rbhl}
\end{equation}
\citep{HoyleLyttleton1939,BondiHoyle1944,Bondi1952}. Unlike the Bondi radius $r_{B} = 2GM_{\bullet}/c_{\rm s,\infty}^{2}$, the capture radius for gas at rest, $\Rbhl$ includes the velocity
of the SBH relative to the gas, so that $\Rbhl = r_{B}/(1+\mathcal{M}_{\rm s}^{2}) = 0.2\,r_{B}$ in our runs. The gas needs $t_{\rm cross} \equiv \Rbhl/v_{\infty} = 2.46\,(M_{\bullet}/10\,\Msun)\,$yr to
cross this radius. The BHL accretion rate is
\begin{equation}
  \Mdot_{\rm BHL} = \frac{4\pi G^{2}M_{\bullet}^{2}\rho_{\infty}}{(v_{\infty}^{2}+c_{\rm s,\infty}^{2})^{3/2}}.
  \label{eq:mdotbhl}
\end{equation}

We simulate two cases, F$_{10,\parallel}$ and F$_{10,\perp}$, which differ only in the direction of the upstream magnetic field relative to the SBH velocity. 
Dust polarization shows that the magnetic field in the Northern Arm is well ordered and lies along the orbital motion of the gas \citep{Roche2018}. An SBH that co-orbits with the arm thus corresponds to a field parallel to the relative velocity, which we simulate as F$_{10,\parallel}$.
F$_{10,\perp}$, with the magnetic field perpendicular to the SBH velocity, represents the opposite limit. Table~\ref{tab:runs} lists all parameters.

We include optically thin radiative cooling as an energy-loss term. The energy loss rate per unit volume is $n_{\rm e}n_{\rm H}\Lambda(T)$, where $n_{\rm H}$
is the hydrogen density and $\Lambda(T)$ is a tabulated cooling function. Above $10^{4}\,$K, $\Lambda$ describes the emission of gas in collisional ionization equilibrium \citep{Schure2009}; below $10^{4}\,$K, it describes the cooling of neutral gas \citep{Koyama2002}. The simulations include no external heating.

\begin{figure*}[!tb]
\centering
\includegraphics[width=\textwidth]{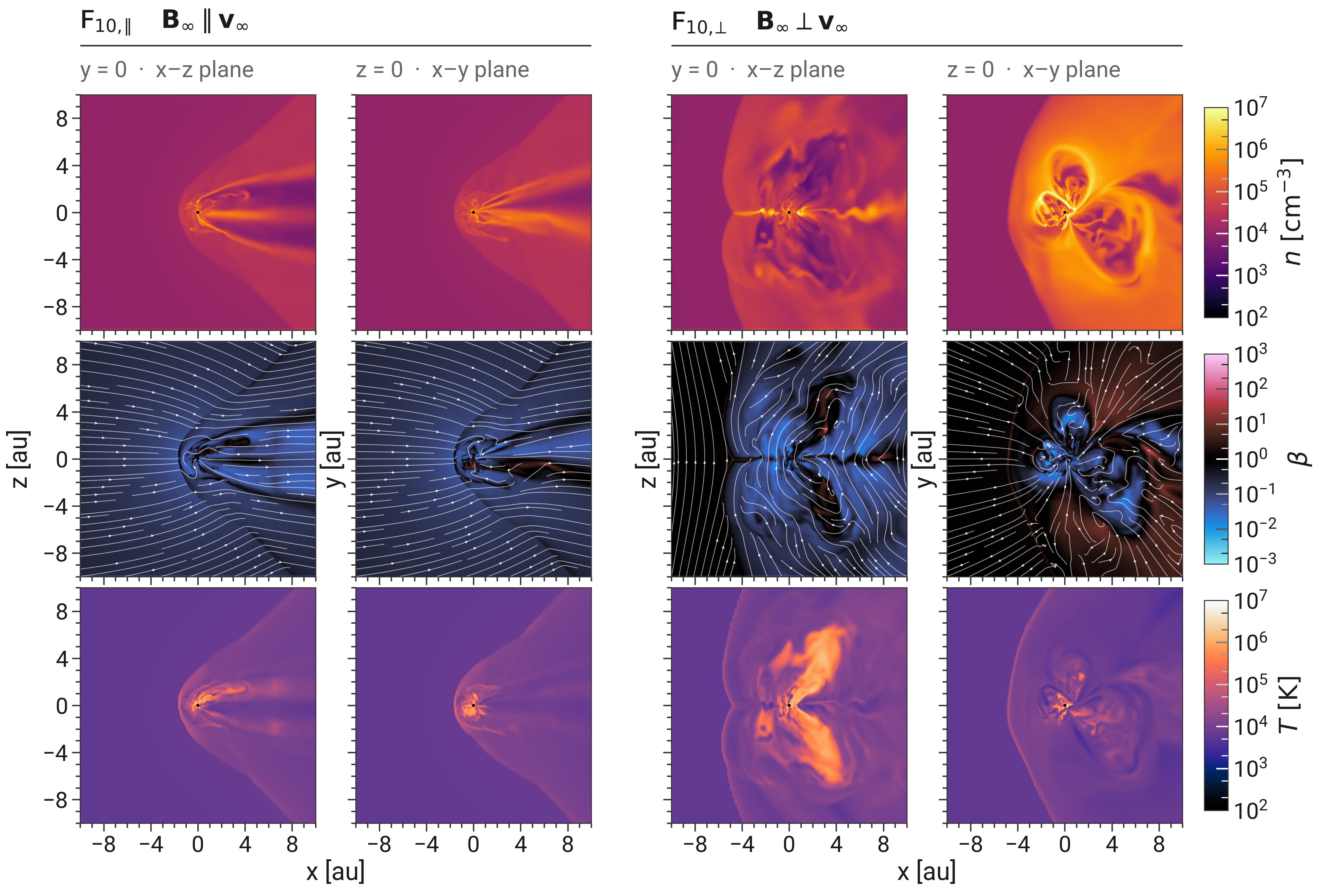}
\caption{Slices through both runs at $t = 150\,$yr. The two left columns show F$_{10,\parallel}$ (upstream magnetic field parallel to
the wind) and the two right columns show F$_{10,\perp}$ (upstream magnetic field perpendicular to the wind). In each pair, the first column is the $y = 0$
plane and the second column is the $z = 0$ plane. Rows: number density (top), plasma $\beta$ with in-plane magnetic field lines (middle), and
temperature (bottom). The wind enters from the left.}
\label{fig:slices}
\end{figure*}

We solve the equations of ideal MHD with \textsc{Athena++} \citep[][Appendix~\ref{app:numerics}]{Stone_2020} in a Cartesian box with half-width $13.2\,\Rbhl$. The base grid has $128^{3}$ cells, and nine nested static mesh refinement (SMR) levels are set at each halving of distance from the origin of the box. Each level halves the cell size, so the smallest cell, $\Delta x_{\min}$, is $512$ times smaller than a base cell.

We impose the sink as a drain zone inside the inner boundary $r_{\rm in} = 20\,\Delta x_{\min}$. In this zone we
exponentially reduce the density and pressure toward floor values. The drain strength rises smoothly from zero at $r_{\rm in}$ and is at full
strength inside $r_{\rm in}/2$ (Appendix~\ref{app:grid}). We do not change the velocity in the sink, so the infalling gas enters without a standing shock at its edge.
We also do not remove magnetic flux. The inner boundary of our simulations is at $0.126\,$au, or $1.3\times 10^{6}\,r_{g}$.  All presented radial profiles start at this radius, and we measure the accretion rate just outside it, at $r_{\rm meas} = 0.136\,$au (Appendix~\ref{app:diagnostics}). Near the sink, some cells can become strongly magnetized and have a low density. In these cells we raise the density
so that the Alfv\'en velocity stays below a set maximum, which keeps the code stable (Appendix~\ref{app:grid}).

At all radii in our simulations the flow is non-relativistic: its magnetization, $\sigma \equiv b^{2}/(\rho c^{2}) \sim 10^{-7}$, is small, where $\rho$ is the mass density and $b^2/2$ is the magnetic pressure in Heaviside--Lorentz units.
We are also well outside the general-relativistic regime at $r \gtrsim 10^{5}\,r_{g}$, so Newtonian gravity is adequate.

We measure the accretion rate $\Mdot$ as the net mass flux inward through a sphere of radius $r$, that is, the inflow minus the outflow
(Appendix~\ref{app:diagnostics}). After the start of a run, the accretion rate
first changes strongly and then settles. Both runs are quasi-steady after $\sim 75\,$yr. We average all results over $125$--$200\,$yr, which spans 30 crossing times. Within this window, the accretion rate has a systematic trend of less than
$10\,\%$. This is smaller than its variation from snapshot to snapshot: the
standard deviation of $\Mdot$ is $10$--$20\,\%$ of its mean (Table~\ref{tab:rates}; Appendix~\ref{app:diagnostics}).

\section{Results}
\label{sec:results}

The detectability of an SBH in the minispiral depends on its accretion rate at the horizon \citepalias{vonFellenberg2026_darkcluster}.
To assess what a realistic accretion rate might be, we first describe the structure of the captured gas (Sect.~\ref{sec:morph}). We then measure the accretion rate and how
it depends on the orientation of the magnetic field (Sect.~\ref{sec:rates}) and on cooling (Sect.~\ref{sec:cooling}). We estimate the accretion rate at the horizon in Sect.~\ref{sec:disc}.

\subsection{Structure of the flow}
\label{sec:morph}

In both runs, a bow shock forms ahead of the SBH and the shocked gas cools. The two orientations differ in where the cooled gas collects. 
Because the magnetic field is dynamical important, the cooled gas more easily travels along field lines while it resists motion perpendicular to field lines.
As a result, the cooled gas tends to collect onto the plane through the SBH that is normal to the upstream magnetic field. In F$_{10,\parallel}$ this plane faces the wind, so the wind pushes the gas downstream where it forms a narrow cone of cold filaments behind the SBH (Fig.~\ref{fig:3d}, left, and left columns of Fig.~\ref{fig:slices}).
The gas then ultimately reaches the SBH along the flow axis.

In F$_{10,\perp}$ the cooled gas instead collects into a thin, dense sheet (Fig.~\ref{fig:3d}, right, and right columns of Fig.~\ref{fig:slices}). The sheet lies in the $z = 0$ plane, which passes through the SBH and is normal to the upstream magnetic field. It reaches from the bow shock, about $7\,$au upstream, to the wake downstream. The $y = 0$ slices in Fig.~\ref{fig:slices} show the sheet edge-on. It has $n \sim 10^{6}$--$10^{7}\,\mathrm{cm^{-3}}$, ten to a hundred times more than the surrounding gas. Its full width at half maximum is $\sim 0.2\,$au, which is $4$--$8$ cells at $1$--$3\,$au. The grid thus resolves the sheet as a structure, but not its true thickness: the cooling length is much smaller than our cells, so the sheet may be thinner than we find. The $z = 0$ slices show the sheet face-on. Its filamentary structure is dynamic, with the number of filaments changing with time, but the sheet itself persists. The sheet stays close to the upstream temperature of $10^{4}\,$K and is the coldest gas inside the bow shock (bottom row of Fig.~\ref{fig:slices}). Compression during infall heats the gas above and below the sheet to $10^{5}$--$10^{6}\,$K. This is comparable to the virial temperature, and much hotter than the $2\times10^{4}\,$K of the gas just behind the bow shock. The sheet is also the only region near the SBH that is not magnetically dominated (middle row of Fig.~\ref{fig:slices}). Inside the sheet $\beta$ rises to unity and above, while $\beta \sim 10^{-2}$ on both sides. Gas with $\beta > 1$, which represents mostly the sheet, carries about $30\,\%$ of the inflow at $1$--$3\,$au and $15\,\%$ at $0.3\,$au. In F$_{10,\parallel}$, gas with $\beta > 1$ carries $10$--$19\,\%$ at the same radii.

The direction of the magnetic field explains why only F$_{10,\perp}$ forms a sheet. Gas whose trajectory is bent toward the SBH by gravity converges onto the $x$-axis by symmetry, and it cools quickly, so it loses its thermal pressure support. In F$_{10,\perp}$ the gas that converges onto the $z = 0$ plane moves along the magnetic field lines, which cross the sheet nearly along $z$ (third column of Fig.~\ref{fig:slices}). This motion does not compress the field, so the field also gives little pressure support and the gas collapses into a thin sheet. In F$_{10,\parallel}$ the gas converges toward the flow axis across the field lines. This compresses the field, and the magnetic pressure resists the convergence. 

Despite similarities in appearance to an accretion disk, the sheet is not supported rotationally. We compute the circularization radius, $r_{\rm circ} = |\langle\mathbf{j}\rangle|^{2}/(GM_{\bullet})$, from the density-weighted mean of the specific angular momentum vector, $\langle\mathbf{j}\rangle$, on the shell at $r_{\rm meas}$. Gas with this angular momentum would orbit the SBH at $r_{\rm circ}$. In both runs the median $r_{\rm circ}$ lies inside the sink (Appendix~\ref{app:comparisons}), so rotation does not support the sheet. Its thickness is set by the cooling rate \citep{Field1965,McCourt2018}, within the resolution limit mentioned above.

\begin{table}[!tb]
\caption{Measured accretion rates and the resulting Eddington ratios.}
\label{tab:rates}
\centering
\begin{threeparttable}
\setlength{\tabcolsep}{3pt}
\begin{tabular}{lccccc}
\toprule
Run & $\Mdot$ & $\sigma/\langle\Mdot\rangle$ & $r_{\rm circ}$ & $\lEdd$ & $\lambda_{\rm Edd,UL}$ \\
    & $[\Msun\,\mathrm{yr^{-1}}]$ & & $[r_{g}]$ & (hybrid) & (Eq.~\ref{eq:extrap}) \\
\midrule
F$_{10,\parallel}$ & $1.53 \times 10^{-11}$ & 0.10 & $1.2\times10^{4}$ &  $2.0 \times 10^{-7}$ & $2.6 \times 10^{-6}$ \\
F$_{10,\perp}$     & $6.51 \times 10^{-11}$ & 0.20 & $7.7\times10^{4}$ & $6.0 \times 10^{-7}$ & $8.0 \times 10^{-5}$ \\
\bottomrule
\end{tabular}
\begin{tablenotes}\small
  \item $\Mdot$ is the median at $r_{\rm meas}$ over the averaging window (Sect.~\ref{sec:setup}), and $\sigma/\langle\Mdot\rangle$ is its standard deviation divided by its mean. $r_{\rm circ}$ is the median circularization radius (Appendix~\ref{app:comparisons}). The hybrid $\lEdd$ uses Eq.~(\ref{eq:hybrid}). The last column extrapolates with the exponent of each run (Eq.~\ref{eq:slope}) to the horizon, Eq.~(\ref{eq:extrap}), and is an upper limit denoted as $\lambda_{\rm Edd,UL}$.
\end{tablenotes}
\end{threeparttable}
\end{table}

\subsection{Dependence on the magnetic field orientation}
\label{sec:rates}

\begin{figure}[!t]
\centering
\includegraphics[width=\columnwidth]{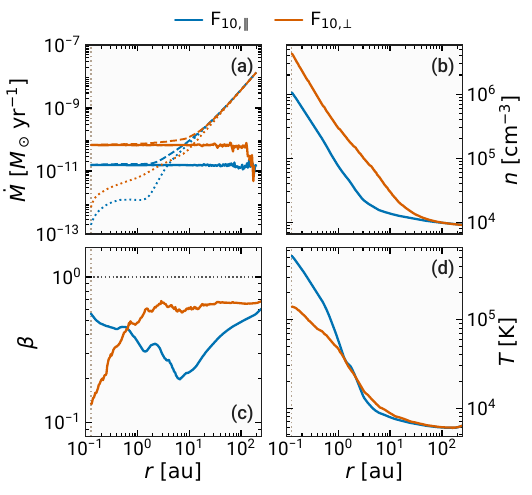}
\caption{Time-averaged shell profiles for both simulations: (a) accretion rate, (b) number density, (c) plasma $\beta$, and (d)
temperature. In panel (a), the accretion rate $\Mdot$ (inflow minus outflow) is solid, the inflow rate is dashed and the outflow rate is dotted.
We show $\Mdot$ only inside $200\,$au, the largest sphere that fits inside the simulation box. The vertical dotted lines mark the inner boundary, $r_{\rm in}$. The horizontal dotted line in panel (c) marks $\beta = 1$. The averaging window is $125$--$200\,$yr.}
\label{fig:profiles}
\end{figure}

Figure~\ref{fig:profiles}(a) shows the radial profiles of the accretion rate and of its inflow and outflow parts for both simulations. In each run, $\Mdot$ is nearly constant with radius, as expected for a flow that is steady on average. Table~\ref{tab:rates} lists $\Mdot$ at $r_{\rm meas}$. In otherwise identical simulations, the orientation of the magnetic field changes the accretion rate on average by a factor of four:
\begin{equation}
  \frac{\Mdot(\mathbf{B}_{\infty} \perp \mathbf{v}_{\infty})}{\Mdot(\mathbf{B}_{\infty} \parallel \mathbf{v}_{\infty})} = 4.2.
  \label{eq:orientation}
\end{equation}
From snapshot to snapshot, this ratio varies between $3$ and $6$. It is larger than the value of $2$--$3$ predicted by the fitting formula of \citet{Lee2014}, which was calibrated on isothermal MHD simulations of BHL accretion.
The larger ratio may come from the fact that our simulations measure the accretion rates well inside the BHL radius.
Specifically, in F$_{10,\parallel}$ the accretion rate that reaches the sink falls faster than in F$_{10,\perp}$ as the sink
becomes smaller (Sect.~\ref{sec:horizon}), meaning that if our inner boundary radius were larger the measured ratio of accretion rates would be closer to unity. The accretion rate in both simulations also varies in time: the maximum accretion rate tends to be $2.7$--$4.5$ times its minimum
(Fig.~\ref{fig:edd}). The brightness of an SBH at a single epoch can thus differ from its mean by a factor of a few.

The magnetic field can also explain why F$_{10,\parallel}$ accretes less than F$_{10,\perp}$. In BHL accretion, gas from both sides of the SBH converges behind it into a shock, where it cools and becomes bound. In F$_{10,\parallel}$ the converging gas moves across the field lines, and the magnetic pressure resists its compression (Sect.~\ref{sec:morph}). The shock is weaker, so the gas cools less and stays less bound. The SBH thus captures gas only from a smaller radius, where the converging gas is fast enough to shock strongly. 
Evidence for this is seen in the fact that the outflow rate falls below half of the inflow rate inside $\sim 4\,$au in F$_{10,\parallel}$ compared to $\sim 12\,$au ($0.8\,\Rbhl$) in F$_{10,\perp}$ (Fig.~\ref{fig:profiles}a). The compressed field also makes F$_{10,\parallel}$ almost three times more magnetized than F$_{10,\perp}$ near $10\,$au ($\beta \sim 0.2$ against $0.6$; Fig.~\ref{fig:profiles}c). Inside $\sim 0.6\,$au the order reverses. This is becasue at this point the inflow becomes more radial. In F$_{10,\parallel}$ the gas reaches the SBH along the flow axis, nearly along the field lines, while in F$_{10,\perp}$ the radial inflow crosses the field lines, compressing them and enhancing the field strength more efficiently.

Both runs have $\beta < 1$ at all radii inside $100\,$au when we average over spherical shells. Here $\beta$ is the ratio of the shell
averages of gas pressure and magnetic pressure, each weighted by density. The captured gas is thus magnetically dominated on average, although the $\beta > 1$ gas of the sheet carries a large part of the inflow
(Sect.~\ref{sec:morph}). Magnetic fields this strong suppress quasi-spherical accretion in the simulations of \citet{IgumenshchevNarayan2002},
\citet{Pen2003} and \citet{Pang2011}. Our inner flow resembles a magnetically arrested flow, in which accumulated magnetic flux can hold back the
inflow. However, reliably classifying a Newtonian simulation with an artificial inner boundary as magnetically arrested is difficult due to the sensitivity of the magnetic flux accumulation and transport to the choice of boundary conditions (see Appendix~\ref{app:grid}).

\subsection{Suppression of the outflow due to cooling}
\label{sec:cooling}

To isolate the effect of cooling, we repeated F$_{10,\perp}$ without cooling, as an adiabatic run. Both comparison runs use seven SMR levels, and we average them over $60$--$100\,$yr ($\approx 16\,t_{\rm cross}$). With cooling, $\Mdot$ is four times higher than in the adiabatic run. 

Cooling raises the accretion rate because it reduces the outflow, not because it increases the inflow. Through the sphere of radius $\Rbhl$, both runs have the same inflow rate to within $7\,\%$. The two runs differ in the gas that leaves this sphere again. This outflow is $89\,\%$ of the inflow in the adiabatic run and $59\,\%$ in the run with cooling. Efficient cooling makes the shocked gas behave like gas with a lower adiabatic index. In the BHL simulations of \citet{Ruffert1996}, a lower adiabatic index likewise raises the accretion rate and makes the shock cone denser.

\section{Discussion}
\label{sec:disc}
Our companion study \citepalias{vonFellenberg2026_darkcluster} estimated the accretion rate at the horizon
by combining the analytic BHL accretion rate with the magnetically arrested scaling of \citetalias{Lalakos2025}.
We first compare our measured accretion rates with the BHL accretion rate (Sect.~\ref{sec:disc_bhl}).
We then estimate how the accretion rate changes between our inner boundary and the horizon (Sect.~\ref{sec:horizon}).
Finally, we discuss what the resulting Eddington ratios imply for the detectability of SBHs with MICADO (Sect.~\ref{sec:disc_micado}).

\subsection{Comparison with the analytic accretion rate}
\label{sec:disc_bhl}

The accretion rates measured at $r_{\rm meas}$ (Table~\ref{tab:rates}) are $0.96$ (F$_{10,\perp}$) and $0.23$ (F$_{10,\parallel}$) times the magnetized BHL rate (i.e., the BHL rate that includes the Alfv\'en velocity in the effective velocity).
The agreement in the case of F$_{10,\perp}$ is significant: since our inner boundary radius is well within the BHL radius, this means that very little gas is lost to outflows, as we shall demonstrate explicitly in the next subsection.  
In particular, the efficient cooling in our simulations aligns with the BHL assumption that shocked gas quickly radiates away its heat and becomes bound; in contrast, when we turn off cooling the accretion rate in F$_{10,\perp}$ drops by a factor of $\sim4$.
On the other hand, even with efficient cooling, F$_{10,\parallel}$ displays an accretion rate $\sim 4$ times smaller than the BHL rate because the dynamically important parallel magnetic field effectively decreases the BHL radius (and thus the amount of gas that is bound to the black hole) as argued in Sect.~\ref{sec:rates}.
This result demonstrates one of the limitations of the BHL model, which does not account for geometric MHD effects.

\subsection{Accretion rate at the horizon}
\label{sec:horizon}

Our effective inner boundary lies at $\sim 10^{6}\,r_{g}$. To obtain $\lEdd$ at the horizon, we must extrapolate the accretion rate inward by about six orders of magnitude in radius. In generic accretion models, outflows can remove gas at all radii, resulting in an inflow rate that can decrease inward as $\Mdot_{\rm in} \propto r^{s}$, where $0 < s < 1$.
Simulations of hot, turbulent flows find $s \approx 1/2$, whether they are hydrodynamic, MHD, or GRMHD (Sect.~\ref{sec:intro}).

To measure $s$ in our simulations, we repeated both runs with one and two fewer SMR levels, which makes the sink two and four times larger (Appendix~\ref{app:ladder}). We find that the accretion rate that reaches the sink decreases only slowly as the sink becomes smaller. A power law $\Mdot \propto r_{\rm in}^{s}$ through the three simulations (Fig.~\ref{fig:slope}) gives
\begin{equation}
  s = 0.097 \;\;(\perp), \qquad s = 0.243 \;\;(\parallel).
  \label{eq:slope}
\end{equation}
In these tests the sink radius and the cell size change together, but we confirm that these measurements are robust in Appendix~\ref{app:fixedrin} by changing them independently. 
These relatively small values of $s$ imply that outflows in our radiatively efficient simulations are weaker than those in radiatively inefficient flows.
We confirm this by plotting the inflow and outflow rates separately for each simulation in Fig.~\ref{fig:levels_profiles}.
Roughly independent of sink size, within $\sim 12\,$au in F$_{10,\perp}$ and $\sim 4\,$au in F$_{10,\parallel}$, nearly all the gas flowing inward is accreted.
The larger $s$ for F$_{10,\parallel}$ compared to F$_{10,\perp}$ is not primarily due to increased outflow but to a stronger dependence of the inflow rate on sink size. 
That is, for F$_{10,\parallel}$, increasing the sink size increases the amount of gas that is inflowing within the BHL radius, while for F$_{10,\perp}$ the inflow rate is relatively insensitive to the sink size.
We speculate that this is caused by the smaller effective BHL radius in F$_{10,\parallel}$, which makes the ratio $r_{\rm in}/\Rbhl$ larger for the same computational grid.
As we then increase $r_{\rm in}$ to measure $s$, this ratio can get large enough to unphysically enhance inflow.
Alternatively, the steeper index could be caused by more efficient cooling in F$_{10,\perp}$ compared with F$_{10,\parallel}$ due to the higher densities in the sheet.

We expect our measured values of $s$ to hold for all radii where cooling is efficient.  To quantify this, we compare the inflow time, $t_{\rm inflow} \approx r/|v_{r}|$, to the cooling time, $t_{\rm cool}$. For the gas that flows inward, $t_{\rm cool}/t_{\rm inflow} \approx$ $0.13$--$0.2$ at $1$--$2\,$au. 
The captured gas thus loses its heat before it can drive outflows (Sect.~\ref{sec:cooling}), and nearly all of it falls inward. 
As the inflow continues on to smaller radii, two different effects can reduce the efficiency of cooling.  
First, for bremsstrahlung at a fixed accretion rate, $t_{\rm cool}/t_{\rm ff}$ grows as $r^{-1/2}$, where $t_{\rm ff}$ is the free-fall time.  
Second, at the circularization radius, free-fall will cease and the gas will accumulate into a disk where it can only continue to fall inward by shedding angular momentum. 
The circularization process will result in shocks that heat the gas to roughly the virial temperature, potentially inducing a transition to a radiatively inefficient flow.  
Inside $r_{\rm circ}$ it is therefore not unreasonable to expect a hot, rotating flow. The captured gas is already magnetically dominated at $r_{\rm meas}$ and carries magnetic flux inward (Sect.~\ref{sec:rates}), so this inner flow would likely become magnetically arrested.
This hypothesis is supported by the results of \citet{Guo2024}, who studied galactic-scale feeding in the radiatively efficient regime using multi-scale simulations spanning $\sim 6$ orders of magnitude in radius.  
Similar to our results, they found that the larger-scale accretion flow is inflow-dominated (corresponding to a shallow dependence on $r$ for $\dot M_{\rm in}$) and characterized by magnetized filaments. 
As they tracked this gas down to the circularization radius, however, these filaments collect into a cold, dense disk, which then itself transitions into a hot flow that resembles a magnetically arrested disk at even smaller radii (see their Figs.~1 and 2).
At roughly the same radial location at which this disk forms, the outflow rate becomes comparable to the inflow rate, and $\dot M_{\rm in}$ steepens to roughly $\propto r^{0.5}$, as expected for hot accretion flows (see their Fig.~5, left panel).

We therefore build a hybrid estimate of the accretion rate at the event horizon. 
Unlike our companion study \citepalias{vonFellenberg2026_darkcluster}, we do not apply the scaling of \citetalias{Lalakos2025} directly to the BHL accretion rate.
Instead, we extrapolate our measured accretion rate inward with our measured value of $s$ down to $r_{\rm circ}$.\footnote{For simplicity, in this estimate we assume that the transition to a radiatively inefficient flow happens at $r_{\rm circ}$ (as roughly observed in \citealt{Guo2024}) instead of at the radius where the extrapolated $t_{\rm cool}/t_{\rm inflow}$ reaches unity.  
To obtain a more accurate estimate, zoom-in, multi-scale simulations are required; we reserve this for future work.} 
At this radius we assume that the flow becomes radiatively inefficient, and use the \citetalias{Lalakos2025} exponent $\approx 0.66$ down to $10\,r_{g}$:
\begin{equation}
  \Mdot(10\,r_{g}) = \Mdot(r_{\rm meas})\left(\frac{r_{\rm circ}}{r_{\rm meas}}\right)^{s}\left(\frac{10\,r_{g}}{r_{\rm circ}}\right)^{0.66},
  \label{eq:hybrid}
\end{equation}
and $\lEdd = \Mdot(10\,r_{g})/\Mdot_{\rm Edd}$. Since \citetalias{Lalakos2025} found that the inflow rate is nearly independent of radius inside $\sim 10\,r_{g}$, we hold it constant there. 
We use the measured exponent of each run, $s = 0.097$ for F$_{10,\perp}$ and $s = 0.243$ for F$_{10,\parallel}$ (Eq.~\ref{eq:slope}), and its median $r_{\rm circ}$, $7.7\times10^{4}$ and $1.2\times10^{4}\,r_{g}$, respectively (Appendix~\ref{app:comparisons}).

\begin{figure}[!tb]
\centering
\includegraphics[width=\columnwidth]{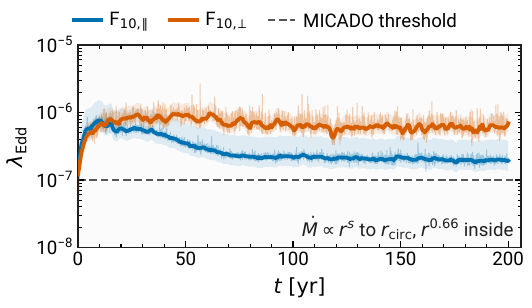}
\caption{Eddington ratio at the horizon as a function of time from the hybrid estimate (Eq.~\ref{eq:hybrid}). Thin lines show single snapshots, and thick lines are rolling medians over $2\,$yr. The shaded bands span the $1\sigma$ scatter of $r_{\rm circ}$ between snapshots. The dashed line marks the MICADO detection threshold.}
\label{fig:edd}
\end{figure}

We emphasize that while this hybrid estimate is somewhat crude, a naive extrapolation using our measured values of $s$ would almost certainly be an overestimate of the horizon-scale accretion rate, while a direct application of the steeper scalings seen in hot accretion flows would almost certainly be an underestimate.  
Applying Eq.~\eqref{eq:hybrid} thus allows us to adopt an intermediate approach using physically motivated arguments, even if the exact values of the exponents and transition radii are uncertain.

Figure~\ref{fig:edd} shows $\lEdd$ from the hybrid estimate as a function of time, and Table~\ref{tab:rates} gives the medians: $2\times10^{-7}$ for F$_{10,\parallel}$ and $6\times10^{-7}$ for F$_{10,\perp}$. Both runs lie above the MICADO threshold of $\lEdd \approx 10^{-7}$ (even at the lower edge of their bands representing the standard deviation). F$_{10,\perp}$ circularizes further out than F$_{10,\parallel}$, so its steeper inner part starts at a larger radius. At the horizon, the ratio between the two orientations thus falls from the measured $4.2$ to $3.0$. If the gas kept cooling efficiently down to the horizon, the measured exponents would hold at all radii,
\begin{equation}
  \lEdd = \frac{\Mdot(r_{\rm meas})}{\Mdot_{\rm Edd}} \left(\frac{r_{s}}{r_{\rm meas}}\right)^{s},
  \label{eq:extrap}
\end{equation}
where $r_{s} = 2\,r_{g}$ is the horizon of a non-spinning SBH. This upper limit is $13$ (F$_{10,\parallel}$) and $130$ (F$_{10,\perp}$) times higher than the hybrid estimate (Table~\ref{tab:rates}). If instead the flow were hot at all radii, with $s = 1/2$, $\lEdd$ would be $30$--$230$ times lower than with the measured exponents, within a factor of $2.4$ of the hybrid estimate.

The hybrid estimate is model dependent. The radius $r_{\rm circ}$ lies inside our sink, where we cannot test whether a rotating, hot flow forms. With the magnitude $\langle|\mathbf{j}|\rangle$ instead of the coherent $|\langle\mathbf{j}\rangle|$, $r_{\rm circ}$ would be $7$--$15$ times larger and $\lEdd$ about three times lower (Appendix~\ref{app:comparisons}). The gas could also stop cooling efficiently outside $r_{\rm circ}$. In F$_{10,\parallel}$ the ratio of the cooling time to the inflow time rises to $0.8$ at our inner boundary, so the steeper scaling may start further out in that configuration, which would lower $\lEdd$. The outflows that make the scaling of \citetalias{Lalakos2025} steeper than $\sim 1/2$ come partly from the jets of a rapidly spinning black hole ($a = 0.94$), so if the black hole is slowly rotating the the slope might be closer to $s\sim 1/2$ and the estimate of $\lEdd$ correspondingly larger.

Finally, the sink does not remove magnetic flux, so the magnetic field near our inner boundary depends partly on our boundary condition. A general-relativistic simulation that zooms in on the inner flow can remove these uncertainties.

\subsection{Implications for MICADO detectability}
\label{sec:disc_micado}

Our companion study \citepalias{vonFellenberg2026_darkcluster} estimates the accretion rate with the BHL accretion rate (Eq.~\ref{eq:mdotbhl}), multiplied by the radiatively inefficient, magnetically arrested scaling of \citetalias{Lalakos2025} (Eq.~\ref{eq:lalakos}). It evaluates the BHL radius at the effective velocity $v_{\rm eff} =
(v_{\infty}^{2}+c_{\rm s,\infty}^{2})^{1/2}$. For a co-orbiting $10\,\Msun$ SBH at $n_{e} = 10^{4}\,\mathrm{cm^{-3}}$, this prescription gives
$\lEdd \approx 2\times10^{-7}$ (assuming $\eta = 0.1$). The accretion rate scales with density, so at the density of our runs, $n_{e} \simeq 5\times 10^{3}\,\mathrm{cm^{-3}}$ ($n_{\infty} = 10^{4}\,\mathrm{cm^{-3}}$), it gives $\lEdd \approx 10^{-7}$, close to the MICADO detection threshold. The prescription omits two effects that we find to be important. 
First, cooling is so efficient that the outflow rates are strongly suppressed, resulting in an effective scaling of the inflow rate that is much shallower than in hot flows. 
This shallower scaling should hold until the gas becomes radiatively inefficient at smaller radii, and it raises the estimate of $\lEdd$.
Second, it omits the orientation of the magnetic field
relative to the SBH velocity, which can change the accretion rate by a factor of $\sim 4$ (Sect.~\ref{sec:rates}). For a co-orbiting SBH the observed magnetic field direction favors the parallel case (Sect.~\ref{sec:setup}), but the local field direction may vary. The detectable population is thus expected to have a distribution of $\lEdd$ between the parallel and perpendicular values.

For a co-orbiting $10\,\Msun$ SBH, our hybrid estimate that combines the inflow rate's scaling expected for both the radiatively inefficient and radiatively efficient regions of the flow gives $\lEdd = 2\times10^{-7}$ for the favored parallel orientation and $6\times10^{-7}$ for the perpendicular one (Sect.~\ref{sec:horizon}). These values are two and six times above our estimate in \citetalias{vonFellenberg2026_darkcluster}. If instead we were to simply use our measured exponents all the way down to the horizon (i.e., assuming that the flow remains radiatively efficient at all radii), then our estimates for $\lEdd$ would be $26$--$800$ times above those in \citetalias{vonFellenberg2026_darkcluster}. These values represent effective upper limits.

The MICADO detection limit of $\lEdd \gtrsim 10^{-7}$ from \citetalias{vonFellenberg2026_darkcluster} quoted above was obtained by using the spectral energy distribution (SED) model of \citet{Pesce2021} for a given pair of ($M_\bullet$, $\lEdd$) and comparing its near-infrared luminosity to the expected sensitivity of the ELT at those wavelengths.
Similarly, since our simulations do not directly model the horizon-scale accretion flow and thus cannot predict the resulting emission from first principles, we use the same SED model.
Specifically, for a $10\,\Msun$ SBH, the near-infrared luminosity rises from $\sim 10^{29}\,\mathrm{erg\,s^{-1}}$ at $\lEdd = 10^{-7}$, close to the ELT detection limit in the Galactic Center, to $\sim 10^{32}\,\mathrm{erg\,s^{-1}}$ at $\lEdd = 10^{-5.5}$. Our hybrid estimate for SBHs co-orbiting with the minispiral thus predicts luminosities on the lower end of this range, but well above the detection limit. 
Black holes with larger masses would be more easily detectable, as would black holes passing through regions of the minispiral that have higher densities.
While these results are promising for SBH detection, simulations that model the full dynamical range of accretion coupled with general-relativistic radiation transport calculations are needed to fully confirm this result.

Here we have focused on co-orbiting SBHs with low velocities relative to the minispiral gas ($\mathcal{M}_{\rm s} = 2$). SBHs that move faster would likely accrete less, because the BHL accretion rate decreases as $(v_{\infty}^2 + c_{\rm s,\infty}^2 + v_{\rm A,\infty}^2)^{-3/2}$, where $v_{\rm A,\infty}$ is the Alfv\'{e}n velocity of the minispiral. Based on our estimates, this makes detection of $10\,\Msun$ black holes with orbits significantly misaligned with the minispiral unlikely; precisely characterizing the range of relative velocities that are detectable is beyond the scope of this work.
\section{Conclusions}
\label{sec:summary}

We simulated how SBHs that move through the Galactic Center minispiral accrete, using 3D ideal-MHD simulations of a SBHs in
uniform, radiatively cooling, and magnetized winds with $\beta_{\infty} = 1$. The captured gas is magnetically dominated on average. When the upstream magnetic field is perpendicular to the SBH velocity, the cooled gas falls along the field lines into a thin, cold sheet that contains the SBH and is not supported by rotation. When the field is parallel, the wind drags the cooled gas downstream into a narrow cone of filaments. Cooling suppresses the outflow and raises the net accretion rate by a factor of four compared with an adiabatic run. A magnetic field parallel to the SBH velocity, the orientation that dust polarization favors for a co-orbiting SBH, gives a four times lower accretion rate than a perpendicular one. 

The accretion rate that reaches the sink decreases only slowly as the sink becomes smaller.
Close to the SBH, nearly all gas that flows inward is accreted, because it cools before it can drive outflows. 
Since the circularization radius of the gas, $r_{\rm circ}$, is well inside the inner boundary of the simulation, in order to make a prediction for the accretion rate at the event horizon we assume that the flow transitions to a hot, magnetically arrested state at $r_{\rm circ}$.
This allows us to combine our measured shallow dependence of the inflow rate on radius with the steeper scaling found in radiatively inefficient GRMHD simulations \citepalias{Lalakos2025}. 
This hybrid estimate gives $\lEdd = 6\times10^{-7}$ (perpendicular) and $2\times10^{-7}$ (parallel) for a $10\,\Msun$ SBH, both above our estimated MICADO threshold of $\lEdd \approx 10^{-7}$ from \citetalias{vonFellenberg2026_darkcluster}. 
The main uncertainty in our predictions is how the inflow rate decreases with radius in the region inside our inner boundary, at $r \lesssim 10^{6}\,r_{g}$. 
Furthermore, the simple SED model we used to estimate the near-infrared luminosity given a horizon-scale accretion rate is no substitute for a first-principles calculation of the radiative transport from a GRMHD simulation of the inner flow.
A broader survey of the parameters and a general-relativistic simulation of the inner flow alongside general-relativistic ray-tracing and Monte Carlo calculations will address these points in future work.
Nevertheless, this work, alongside \citetalias{vonFellenberg2026_darkcluster}, strongly motivates future observational searches for SBHs in the Galactic Center with the ELT.

\begin{acknowledgements}

M.~L. and M.~Z. acknowledge the support of the Czech Science Foundation Junior Star grant no. GM24-10599M. S.~D.~v.~F. gratefully acknowledges the support of the Alexander von Humboldt Foundation through a Feodor Lynen Fellowship and thanks CITA for their hospitality and collaboration. We acknowledge the support of the Natural Sciences and Engineering Research Council of Canada (NSERC), funding reference numbers RGPIN-2023-04844 and ALLRP 592744 (B.~R.). B.~R. is supported by a grant from the Simons Foundation (MP-SCMPS-00001470) and by the Canadian Space Agency (23JWGO2A01).
The computational resources and services used in this work were partially provided by facilities supported by the VSC (Flemish Supercomputer Center), funded by the Research Foundation Flanders (FWO) and the Flemish Government -- department EWI, and by Compute Ontario and the Digital Research Alliance of Canada (\url{https://www.alliancecan.ca/en}) compute allocation \texttt{rrg-ripperda}.
The large language model \texttt{Claude} (Anthropic) was used for language editing of the manuscript; the authors take full responsibility for its content.

\end{acknowledgements}

\bibliographystyle{aa}
\bibliography{references}

\appendix
\section{Setup and numerical methods}
\label{app:numerics}

\begin{table*}[t]
\caption{Simulation parameters. All runs use a $128^{3}$ base grid with nine SMR levels.}
\label{tab:runs}
\centering
\begin{threeparttable}
\begin{tabular}{lccccccccc}
\toprule
Run & $M_{\bullet}$ & $\mathbf{B}_{\infty}$ orient. & $\beta_{\infty}$ & $n_{\infty}$ & $\Rbhl$ & $L_{\rm box}/2$ & $r_{\rm in}$ & $\Delta x_{\min}$ &
$r_{\rm in}/r_{g}$\\
    & $[\Msun]$ &                              & & [cm$^{-3}$] & [au] & $[\Rbhl]$ & [au] & [au] & \\
\midrule
F$_{10,\perp}$      & 10  & $\perp\hat{x}$     & 1  & $10^{4}$            & 15.6  & 13.2 & 0.126 & 0.0063 & $1.3 \times 10^{6}$ \\
F$_{10,\parallel}$  & 10  & $\parallel\hat{x}$ & 1  & $10^{4}$            & 15.6  & 13.2 & 0.126 & 0.0063 & $1.3 \times 10^{6}$ \\
\bottomrule
\end{tabular}
\begin{tablenotes}\small
  \item All runs: $v_{\infty} = 30\,\mathrm{km\,s^{-1}}$, $T_{\infty} = 10^{4}\,$K, $c_{\rm s,\infty} = 15\,\mathrm{km\,s^{-1}}$ ($\mathcal{M}_{\rm s} =
        2$), $\gamma = 5/3$, $\mu = 0.62$, with optically thin radiative cooling. $\hat{x}$ is the direction of the incoming wind. $L_{\rm box}/2$ is
        the domain half-width; $r_{\rm in}$, the outer edge of the drain zone, is the inner boundary.
\end{tablenotes}
\end{threeparttable}
\end{table*}

\label{app:grid}

We use the van Leer integrator, the HLLE Riemann solver and the
constrained-transport scheme \citep{GardinerStone2008} to maintain $\nabla \cdot \mathbf{B} = 0$ to machine precision.

We place the inner boundary at $r_{\rm in} = 20\,\Delta x_{\min}$, so that the drain zone between $r_{\rm in}/2$ and $r_{\rm in}$ spans ten cells. We cannot move it much closer to the SBH, because the event horizon lies nearly six decades inside it. Covering those decades at fixed resolution per radius would shorten the time step by eight to nine orders of magnitude. 

Inside $r_{\rm in}$, at each time step we scale the density and pressure as
\begin{equation}
  (\rho,\,p) \rightarrow (\rho,\,p)\,\exp\!\left[-f(r)\,\frac{\Delta t}{\tau}\right], \qquad \tau = \frac{\Delta x_{\rm local}}{v_{\rm ff}},
  \label{eq:drain}
\end{equation}
where $\Delta x_{\rm local}$ is the local cell size, $v_{\rm ff} = (4GM_{\bullet}/r_{\rm in})^{1/2}$ is the free-fall speed at $r_{\rm in}/2$, and
\begin{equation}
  f(r) =
  \begin{cases}
    1, & r \le r_{\rm in}/2,\\
    1 - x^{4}\left(35 - 84x + 70x^{2} - 20x^{3}\right), & r_{\rm in}/2 < r < r_{\rm in},\\
    0, & r \ge r_{\rm in},
  \end{cases}
  \label{eq:drainf}
\end{equation}
with $x = 2r/r_{\rm in} - 1$. This polynomial falls from one to zero with its first three derivatives continuous. After each step the density and pressure floors apply as lower limits. Only the initial state inside $r_{\rm in}/2$ has the floor density and pressure and zero velocity. The magnetic flux that the flow carries into the sink stays
there, and the magnetic field inside the sink continues to evolve under constrained transport. The initial magnetic field comes from a vector
potential that rises smoothly from zero at $r_{\rm in}/2$ to its upstream value at $1.25\,r_{\rm in}$, so that no initial field threads the sink.

We also enforce a maximum Alfv\'{e}n velocity:
\begin{equation}
  v_{\rm A,\max} = \sqrt{10}\,v_{\rm ff}\left(\frac{\Delta x_{\rm local}}{\Delta x_{\min}}\right)^{1/2}.
  \label{eq:vacap}
\end{equation}
In a cell where the Alfv\'{e}n velocity would exceed $v_{\rm A,\max}$, we raise the density to $b^{2}/v_{ \mathrm{A},\max}^{2}$ and reduce the velocity so that
the momentum stays the same. We add the kinetic energy that the gas loses to its thermal energy, but we limit the sound speed to $v_{\rm A,\max}$.
The density and pressure floors in physical units are $n_{\rm floor} \approx 7\times 10^{-4}\,{\rm cm}^{-3}$ and $p_{\rm floor} \approx 6\times
10^{-18}\,{\rm erg\,cm}^{-3}$ (equivalent to $T \approx 70\,$K at the density floor). Both are well below the dynamically relevant range and below the
cooling-curve floor of ${\approx}100\,$K. The floors and the limit on the Alfv\'{e}n velocity act only rarely and only inside $r_{\rm in}$, so they
do not affect the flow outside the inner boundary or any of the physical results of the simulations.

\label{app:cooling}

We include optically thin radiative cooling with the exact exponential algorithm of \citet{Townsend2009}, which is stable
regardless of the local cooling time. The cooling function $\Lambda(T)$ is assembled as a piecewise power law over $10^{2}$--$10^{9}\,$K from the
tabulations of \citet{Schure2009} above $10^{4}\,$K and \citet{Koyama2002} below, following the implementation of \citet{Ressler2018} and
\citet{Solanki2023}. $\Lambda$ assumes three times the solar metallicity, a typical choice in simulations of the gas near Sgr~A* (e.g., \citealt{Cuadra2008,Ressler2018,Calderon2020,Solanki2023}, though see also \citealt{Russell2017,Calderon2025}). For the mean molecular weight we use the hydrogen and metal
mass fractions $X = 0.7$ and $Z = 0.04$. 

\label{app:upstream}
The Introduction compares the cooling time of the gas just behind the bow shock with the free-fall time at the BHL radius. We define the cooling time as
\begin{equation}
  t_{\rm cool} \equiv \frac{\frac{3}{2}n\,k_{B}T}{n_{e}n_{H}\,\Lambda(T)},
  \label{eq:tcool}
\end{equation}
where $n$ is the total particle density. For an SBH that moves at $\mathcal{M}_{\rm s} = 2$, the hydrodynamic jump conditions give $T \simeq 2.1 \times 10^{4}\,$K and $n \simeq 2.3 \times 10^{4}\,\mathrm{cm^{-3}}$ immediately behind the bow shock. The magnetic field weakens the shock. The fast-magnetosonic speed and Mach number of the wind are
\begin{equation}
  v_{\rm ms,\infty} \equiv \left(c_{\rm s,\infty}^{2}+v_{\rm A,\infty}^{2}\right)^{1/2}, \qquad \mathcal{M}_{\rm ms} \equiv \frac{v_{\infty}}{v_{\rm ms,\infty}},
  \label{eq:mms}
\end{equation}
with $v_{\rm ms,\infty} = 22\,\mathrm{km\,s^{-1}}$ for $\beta_{\infty} = 1$. With $\mathcal{M}_{\rm ms} = 1.3$ the jump across a perpendicular shock is weaker, so these values are upper bounds. At this temperature the cooling function used in the simulations gives $\Lambda \simeq 2.5 \times 10^{-22}\,\mathrm{erg\,cm^{3}\,s^{-1}}$ \citep{Schure2009}, hence $t_{\rm cool} \simeq 0.1\,$yr. The free-fall time from the BHL radius, $t_{\rm ff} = (\Rbhl^{3}/GM_{\bullet})^{1/2} \simeq 3\,$yr, is $30$ times longer.

\label{app:diagnostics}

We define the one-way inflow and outflow rates through a shell of radius $r$ as well as the net accretion rate using
\begin{align}
  \Mdot_{\rm in}(r)  &= r^{2}\!\int_{v_{r}<0}\!\rho\,|v_{r}|\,\mathrm{d}\Omega, &
  \Mdot_{\rm out}(r) &= r^{2}\!\int_{v_{r}>0}\!\rho\,v_{r}\,\mathrm{d}\Omega, \label{eq:mdotin}\\
  \Mdot_{\rm net}(r) &= -4\pi r^{2}\,\langle \rho v_{r}\rangle, \label{eq:mdotnet}
\end{align}
where $v_{r}$ is the radial velocity, $\mathrm{d}\Omega = \sin\theta\,\mathrm{d}\theta\,\mathrm{d}\phi$ is the element of solid angle on the
shell, and $\langle \rho v_{r}\rangle$ is the solid-angle average of $\rho v_{r}$ over the full shell. $\Mdot_{\rm in}$ and $\Mdot_{\rm net}$ are
positive for net inflow. All accretion rates in the main text, including those of Table~\ref{tab:rates} and hence $\lEdd$,
are $\Mdot_{\rm net}$. 
We compute shell diagnostics on a spherical resampling of the Cartesian mesh.

We quote accretion rates at $r_{\rm meas} \approx 1.08\,r_{\rm in}$, as the mean of $\Mdot$ over $r_{\rm in} < r < 1.15\,r_{\rm in}$. We also measure $r_{\rm circ}$ at $r_{\rm meas}$.

We identify the onset of the quasi-steady state as the time after which the strong initial changes of $\Mdot$ have ended.
Within the averaging windows, a linear fit changes $\Mdot$ by $8\,\%$ (F$_{10,\parallel}$) and $1\,\%$ (F$_{10,\perp}$), less than the variation from snapshot to snapshot ($\sigma/\langle\Mdot\rangle$ of $0.10$--$0.20$, Table~\ref{tab:rates}). 

\section{Resolution convergence}
\label{app:convergence}

\subsection{Determination of the exponent $s$}
\label{app:ladder}

\begin{figure*}[p]
\centering
\includegraphics[width=0.49\textwidth]{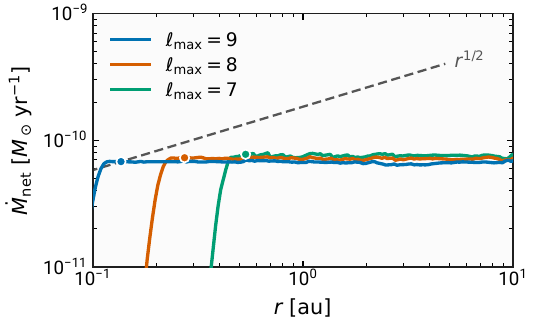}\hfill
\includegraphics[width=0.49\textwidth]{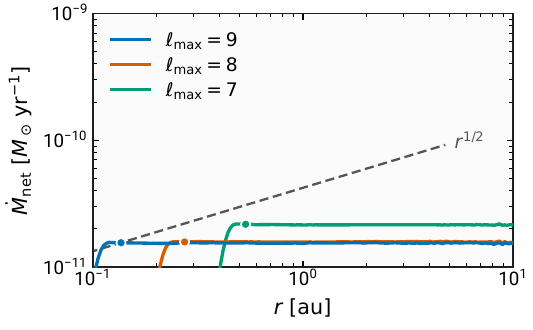}
\caption{Time-averaged radial profile of the net accretion rate, $\Mdot_{\rm net}(r)$, for F$_{10,\perp}$ (left) and F$_{10,\parallel}$ (right) at the seven-,
eight- and nine-level runs on shared axes. Circles mark each level's $r_{\rm meas}$, the point used in the cross-level exponent fit, which gives
$s = +0.097$ and $+0.243$; the dashed line shows an $r^{1/2}$ scaling for comparison.}
\label{fig:slope}
\end{figure*}

We repeated both runs at six, seven and eight SMR levels, with every physical input identical to the nine-level runs. The inner
boundary $r_{\rm in} = 20\,\Delta x_{\min}$ (Appendix~\ref{app:numerics}) scales with the smallest cell, so each level fewer doubles $r_{\rm in}$.
The inner boundary is $r_{\rm in} = 0.126$, $0.252$, $0.504$ and $1.01\,$au at nine, eight, seven and six levels, which is $0.81\,\%$, $1.6\,\%$,
$3.2\,\%$ and $6.5\,\%$ of $\Rbhl = 15.6\,$au. For each orientation, we take the time-averaged $\Mdot$ of the seven-, eight- and nine-level
runs, each at its own $r_{\rm meas}$ just outside its inner boundary (Appendix~\ref{app:diagnostics}). A fit of $\Mdot \propto r_{\rm meas}^{s}$
to these three values (Fig.~\ref{fig:slope}) gives the exponents of Eq.~(\ref{eq:slope}). With three points and two parameters, the fit has a
single degree of freedom and no meaningful formal error. We exclude the six-level run from the fit, because its inner boundary, at $6.5\,\%$ of
$\Rbhl$, is too close to the BHL radius.

\begin{table}[!tb]
\caption{Both runs at different resolutions.}
\label{tab:levels}
\centering
\small
\setlength{\tabcolsep}{4pt}
\begin{threeparttable}
\begin{tabular}{ccccc}
\toprule
 & \multicolumn{2}{c}{$\Mdot_{\rm net}/\Mdot_{{\rm net},9}$} & \multicolumn{2}{c}{$\Mdot_{\rm out}/\Mdot_{{\rm out},9}$} \\
\cmidrule(lr){2-3}\cmidrule(lr){4-5}
$\ell_{\max}$ & $\perp$ & $\parallel$ & $\perp$ & $\parallel$ \\
\midrule
9 & 1    & 1    & 1     & 1     \\
8 & 1.07 & 1.02 & 0.807 & 0.582 \\
7 & 1.13 & 1.39 & 0.605 & 0.292 \\
6 & 1.21 & 2.12 & 0.192 & 0.133 \\
\bottomrule
\end{tabular}
\begin{tablenotes}\small
  \item $\Mdot_{\rm net}$ ratios are medians over $0.3$--$30\,$au; $\Mdot_{\rm out}$ ratios are at
        $1\,$au. All values are averages over $125$--$200\,$yr.
\end{tablenotes}
\end{threeparttable}
\end{table}

Measured with the net accretion rate over a common $125$--$200\,$yr window, the runs with a larger $r_{\rm in}$ accrete more than the nine-level runs
(Table~\ref{tab:levels}). 
Because the net accretion rate is flat in radius in every run (as expected in a steady state), this leads to a roughly constant offset between the different $\dot M$ profiles.
We then estimate $s$ as the logarithmic slope of $\dot M$ versus $r_{\rm in}$.
In practice, we find that this method is more robust than measuring the logarithmic slope of $\dot M_{\rm in}$ in the inner regions of the flow, because the behavior of $\dot M_{\rm in}$ near the inner boundary is altered by the presence of the boundary. 
Figure~\ref{fig:levels_edd} shows the time evolution of the resulting $\lEdd$ extrapolated to the horizon using the measured exponents. 
In reality, we only expect these values of $s$ to hold for roughly $r\gtrsim r_{\rm circ}$ as discussed in the main text, at which point the flow will become radiatively inefficient with a steeper $s$. 
The values of $\lEdd$ in Fig.~\ref{fig:levels_edd} are thus very likely overestimates.

\subsection{Sink radius and resolution}
\label{app:fixedrin}

The runs of Appendix~\ref{app:ladder} fix the sink radius to 20 times the smallest cell size. They cannot show whether $s$ measures a real decrease
of the accretion rate as the sink becomes smaller, or a resolution error for a fixed $r_{\rm in}/\Delta x_{\rm min}$. We therefore ran three further simulations of each
orientation, in which the sink radius and the cell size change separately. Two runs use the eight-level grid with $r_{\rm in} = 0.504$ and
$1.01\,$au ($40$ and $80$ cells), and one run uses the seven-level grid with $r_{\rm in} = 1.01\,$au ($40$ cells). We compare all runs over
$100$--$125\,$yr (Table~\ref{tab:fixedrin}).

At a fixed sink radius, a finer grid changes the perpendicular accretion rate by only $1$--$5\,\%$. The perpendicular exponent is
thus a real dependence on the sink size. In F$_{10,\parallel}$, a finer grid at a fixed sink radius
lowers the accretion rate by $13\,\%$ when the sink radius grows from $20$ to $40$ cells, and by $5\,\%$ from $40$ to $80$ cells. This resolution error thus decreases as the grid becomes finer. From seven to eight levels, where the sink radius and the cell size change together, the parallel accretion rate drops by $27\,\%$ (Table~\ref{tab:levels}). The finer grid accounts for about half of this drop, and the smaller sink for the rest. At a fixed cell size, doubling the
sink radius raises the accretion rate by $9$--$15\,\%$ in F$_{10,\perp}$ and by $19$--$42\,\%$ in F$_{10,\parallel}$. In both orientations, the
accretion rate thus depends more on the sink radius than on the resolution.

\begin{table}[!tb]
\caption{Runs that change the sink radius and the cell size separately.}
\label{tab:fixedrin}
\centering
\small
\setlength{\tabcolsep}{3pt}
\begin{threeparttable}
\begin{tabular}{llcc}
\toprule
Change & Fixed & $\perp$ & $\parallel$ \\
\midrule
$\ell_{\max}$ $7 \to 8$ ($20 \to 40$ cells) & $r_{\rm in} = 0.504\,$au & $1.05$ & $0.87$ \\
$\ell_{\max}$ $6 \to 7$ ($20 \to 40$ cells) & $r_{\rm in} = 1.01\,$au & $1.01$ & $0.87$ \\
$\ell_{\max}$ $7 \to 8$ ($40 \to 80$ cells) & $r_{\rm in} = 1.01\,$au & $1.03$ & $0.95$ \\
\midrule
$r_{\rm in}$ $0.252 \to 0.504\,$au & $\ell_{\max} = 8$ & $1.15$ & $1.19$ \\
$r_{\rm in}$ $0.504 \to 1.01\,$au & $\ell_{\max} = 8$ & $1.09$ & $1.42$ \\
$r_{\rm in}$ $0.504 \to 1.01\,$au & $\ell_{\max} = 7$ & $1.11$ & $1.30$ \\
\bottomrule
\end{tabular}
\begin{tablenotes}\small
  \item Ratio of $\Mdot_{\rm net}$ at $r_{\rm meas}$ after and before the change, averaged over $100$--$125\,$yr.
\end{tablenotes}
\end{threeparttable}
\end{table}

\begin{figure*}[p]
\centering
\includegraphics[width=0.49\textwidth]{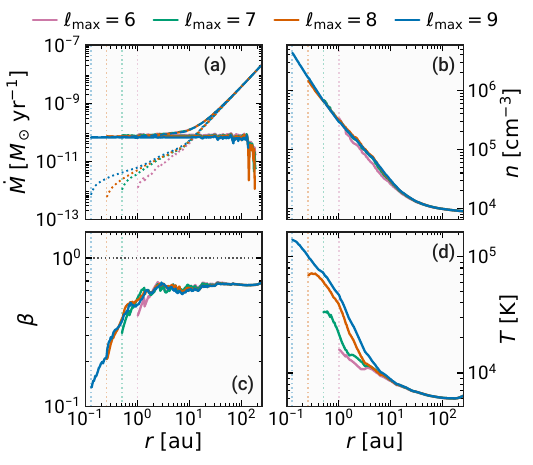}\hfill
\includegraphics[width=0.49\textwidth]{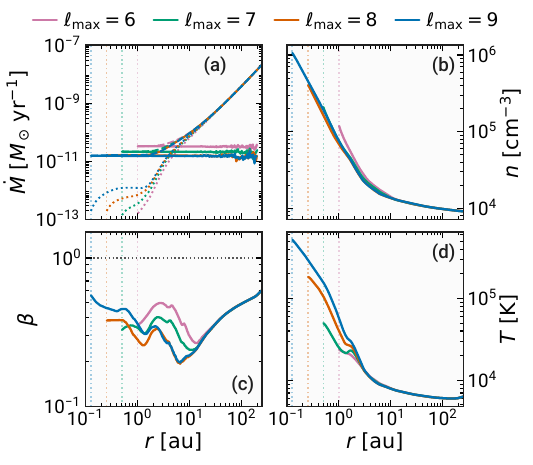}
\caption{Time-averaged radial profiles at six, seven, eight and nine SMR levels for F$_{10,\perp}$ (left) and F$_{10,\parallel}$ (right).
Panels, axes and averaging conventions follow Fig.~\ref{fig:profiles}: (a) accretion rate, with $\Mdot_{\rm net}$ solid, $\Mdot_{\rm in}$
dashed and $\Mdot_{\rm out}$ dotted, (b) number density, (c) plasma $\beta$ and (d) temperature. Every run is averaged over $125$--$200\,$yr. Each profile starts at the
inner boundary $r_{\rm in}$ of its run, which the dotted vertical line of the same color marks. The nine-level curves are the profiles of
Fig.~\ref{fig:profiles}.}
\label{fig:levels_profiles}
\end{figure*}

\begin{figure*}[p]
\centering
\includegraphics[width=0.49\textwidth]{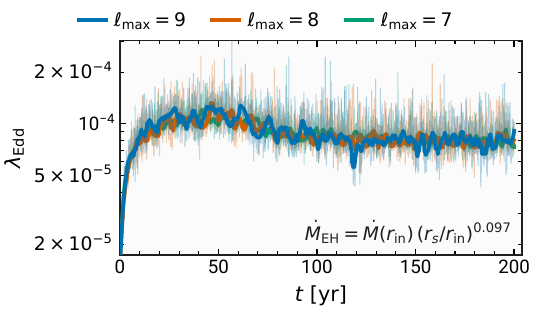}\hfill
\includegraphics[width=0.49\textwidth]{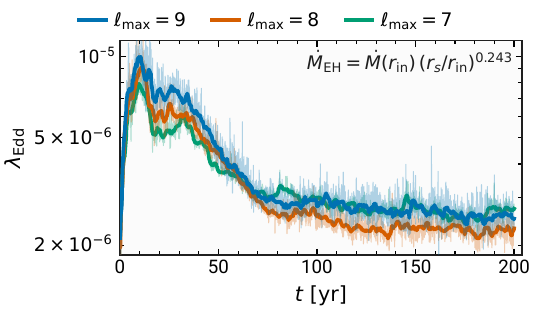}
\caption{Eddington ratio by SMR level, extrapolated with each run's own measured exponent ($s = 0.097$ for F$_{10,\perp}$, left; $s = 0.243$ for
F$_{10,\parallel}$, right).}
\label{fig:levels_edd}
\end{figure*}

\subsection{Radial profiles at different refinement levels}
\label{app:levelsflow}
The previous subsections tested only how the accretion rate at the sink depends on sink size and highest refinement level. Here we test whether or not the flow outside the sink also changes with these parameters.
Figure~\ref{fig:levels_profiles} compares the time-averaged radial profiles at six to nine refinement levels (the main text uses nine).
As discussed in Appendix~\ref{app:ladder}, the runs with fewer refinement levels (and larger sink sizes) return less gas ($\Mdot_{\rm out}$ at $1\,$au, Table~\ref{tab:levels}). At each radius from twice the sink radius of the coarser run out to $30\,$au, we compare the shell averages of the runs with fewer refinement levels with those of the nine-level run, all averaged over $125$--$200\,$yr as in Fig.~\ref{fig:profiles}. At seven and eight levels, the density differs by at most $10\,\%$ in F$_{10,\perp}$ and $16\,\%$ in F$_{10,\parallel}$. In F$_{10,\perp}$, $\beta$ differs by at most $16\,\%$. In F$_{10,\parallel}$, $\beta$ is up to $55\,\%$ higher at seven levels, near $6\,$au, and up to two times higher at six levels. The temperature differs most, by up to $25\,\%$ at eight levels and $56\,\%$ at seven levels, within a few au of the sink. The density outside the sink thus changes little with the number of levels, and the higher accretion rate of the runs with fewer refinement levels comes mainly from their larger sink (Table~\ref{tab:fixedrin}).

\section{Comparison with analytic and GRMHD accretion rates}
\label{app:comparisons}

The same ambient state gives BHL accretion rates spanning a factor of $5.6$ among the formulas in the literature \citep[see][for their provenance]{Edgar2004}. They differ in the normalization ($4\pi$ or $2\pi$), in the velocity dependence [$v^{3}$ or $(v^{2}+c_{s}^{2})^{3/2}$], and in whether they include the Bondi coefficient $\lambda_{s}$, which depends on $\gamma$ and is $1/4$ for $\gamma = 5/3$. We therefore use the analytic accretion rate only to set the overall scale. It does not describe the flow inside the BHL radius. The BHL accretion rate ignores
magnetic field dynamics and gives a single number for the two orientations. A simple correction does not remedy this. The fast-magnetosonic speed, $u$, is between $\max(c_{\rm s,\infty},v_{\rm A,\infty})$ along the field and $(c_{\rm s,\infty}^{2}+v_{\rm A,\infty}^{2})^{1/2}$ across it. If we use it in place of the sound speed \citep[as in][]{Lee2014},
\begin{equation}
  \Mdot_{\rm BHL} \propto \left(v_{\infty}^{2}+u^{2}\right)^{-3/2},
  \label{eq:bhl_ms}
\end{equation}
the accretion rate is between $0.724$ and $0.943$ of the hydrodynamic accretion rate for any direction of propagation. The two orientations can thus differ by at most a factor of $1.3$. The parallel run, however, accretes $4.2$ times less at $r_{\rm meas}$. Only the fits calibrated on isothermal MHD simulations of \citet{Lee2014} reproduce that the perpendicular orientation accretes more (Sect.~\ref{sec:rates}).

For the accretion rate at the horizon, our companion study and the hybrid estimate of Sect.~\ref{sec:horizon} make use of the approximate result of \citetalias{Lalakos2025} (their Eq.~9) for GRMHD simulations of hot flows:
\begin{equation}
  \frac{\Mdot(r_{\rm BH})}{\Mdot_{B}} = (1.0\pm0.2) \times 10^{-3}
  \left(\frac{r_{B}}{2\times10^{5}\,r_{g}}\right)^{-0.66\pm0.03},
  \label{eq:lalakos}
\end{equation}
where $\Mdot(r_{\rm BH})$ is the accretion rate onto the black hole, and $r_{B}$ is the Bondi radius of Sect.~\ref{sec:setup}, which is a factor of two larger than the Bondi radius used in \citetalias{Lalakos2025}. 
Here the Bondi accretion rate is $\Mdot_{B} = 4\pi\lambda_{s}G^{2}M_{\bullet}^{2}\rho_{\infty}/c_{\rm s,\infty}^{3}$. The \citetalias{Lalakos2025} simulations span $r_{B}/r_{g} = 2\times10^{2}$--$2\times10^{4}$, and Eq.~\eqref{eq:lalakos} is a fit to the data for $2\times10^{2}\le r_{B}/r_{g} \le 6\times10^{3}$. 
In our simulations, the more relevant radius is the BHL radius due to the relative motion of the black hole through the gas. 
For our parameters, $R_{\rm BHL}/r_{g} \approx 1.6\times10^8$, which is well above the scale separations studied by \citetalias{Lalakos2025}.
We expect, however, that as long as the flow is radiatively inefficient and turbulent, it will be approximately self-similar and Eq.~\eqref{eq:lalakos} will still apply even for much larger scale separations.

Our companion study assumed that this holds for the SBHs moving through the minispiral and evaluated Eq.~(\ref{eq:lalakos}) with $R_{\rm BHL}$ and $\dot M_{\rm BHL}$ substituted for $r_{B}$ and $\Mdot_{B}$.
However, as we have shown in the main text, our simulations are radiatively \emph{efficient}, and thus Eq.~\eqref{eq:lalakos} does not apply.
Instead, we extrapolate the inflow rate inward using our measured slope of $\dot M$ vs.\ $r_{\rm in}$ until the critical radius at which we expect the flow to become radiatively \emph{inefficient}, at which point Eq.~\eqref{eq:lalakos} becomes valid (Sect.~\ref{sec:horizon}).
We argue in the main text that a reasonable estimate for this critical radius is the circularization radius, $r_{\rm circ}$ (Sect.~\ref{sec:morph}). We compute it per snapshot on the shell at $r_{\rm meas}$
and take the median over the quasi-steady window. 
Using the magnitude $\langle|\mathbf{j}|\rangle$ instead of the coherent $|\langle\mathbf{j}\rangle|$ would raise $r_{\rm circ}$ by factors of $7$--$15$.
This choice is therefore a large source of uncertainty in the hybrid estimate. 
We find $r_{\rm circ} = 1.2 \times 10^{4}$ and $7.7 \times 10^{4}\,r_{g}$ for F$_{10,\parallel}$ and F$_{10,\perp}$, i.e., $0.0095$ and $0.06$ of the respective $r_{\rm in}$. 

\end{document}